\PassOptionsToClass{cameraready}{Interspeech27}
\AddToHook{class/Interspeech27/after}{%
  \author{Yuanzhong}{Zheng}
  \author{An}{Zhu}
  \author{Mingjie}{Chen}
  \author{Youhai}{Jiang}
  \address{VoxNexus, Singapore}
  \email{}
}
\documentclass{Interspeech27}
\providecommand{\citep}[1]{\cite{#1}}

\makeatletter
\def\bstctlcite#1{\@bsphack\@for\@citeb:=#1\do{\edef\@citeb{\expandafter\@firstofone\@citeb}\if@filesw\immediate\write\@auxout{\string\citation{\@citeb}}\fi}\@esphack}
\makeatother
\title{One Gate, Two Channels: Separating Prefix Support from Word Rewards in Acoustic Hotword Filtering}
\begin{document}
\bstctlcite{IEEEexample:BSTcontrol}
\maketitle
\begin{abstract}
In graph-based beam search, acoustic hotword filters control both prefix
support and completed-word rewards. We vary support while preserving
every complete path's final score. On 17,786 GigaSpeech requests with no
eligible rewards, support alone changed 35.4\% of transcripts and added
4.68 errors per 1,000 words. As bias rises from \(s_1\) to \(s_2\), we
predict that new recoveries peak in the acoustic deficit band
\((-s_2,-s_1)\). With same-model CTC scores and linear per-token
rewards, the band endpoints need no calibration. The peak shifted by one
unit as predicted on Mandarin speech. Across six settings, new recovery
rates in this band exceeded those in both neighboring bins by at least
24 percentage points. Reward eligibility alone did not ensure recovery.
On LibriSpeech, extending support at fixed rewards raised hits from 172
to 375 among 516 newly eligible targets. We recommend testing reward
eligibility and search support separately.
\end{abstract}

\hypertarget{introduction}{%
\section{Introduction}\label{introduction}}

Acoustic evidence can filter contextual candidates
\citep{andrusenko2024ctc, nakagome2025wctc, huang2025neural}. In
graph-based decoding, one gate controls both prefix support and
completed-word rewards. Can filtering change a transcript even when no
word can earn a reward? Beyond shallow fusion
\citep{hall2015composition, zhao2019shallow} and deep biasing
\citep{le2021contextualized, sun2021tree, shi2024seaco, yang2024homophone},
acoustic evidence guides speech-LLM prompts
\citep{gu2026vish, guo2026coala, he2025cmt} and gates logit biasing
\citep{wu2026afg}, whereas decoder uncertainty can gate phonetic biasing
\citep{hou2026ugpcb}.

Prior work shows that moving score earlier can change beam pruning
\citep{mohri2001weight, aleksic2015bringing, williams2017rescoring} and
that partial matches can be rewarded or predicted before a word
completes \citep{zhao2019shallow, wang2024kmp, kwok2025kstep}. Standard
unfiltered (U) versus gated (G) comparisons alter both channels at once.
We vary the support and reward lists independently. Holding rewards
fixed lets us measure how support changes recognition while preserving
each complete path's final score.

We study four public recognizers for Mandarin and English. In WeNet, two
bias strengths predict the deficit band where new recoveries peak. On
GigaSpeech, restoring prefix support improved recognition in this band
even with full word rewards. On LibriSpeech, extending support at fixed
rewards more than doubled the number of hits among newly eligible
targets. On SeACo, switching verifiers improved recognition under tight
filtering at matched development pass rates.

\begin{figure}[t]
\centering
\includegraphics[width=\columnwidth]{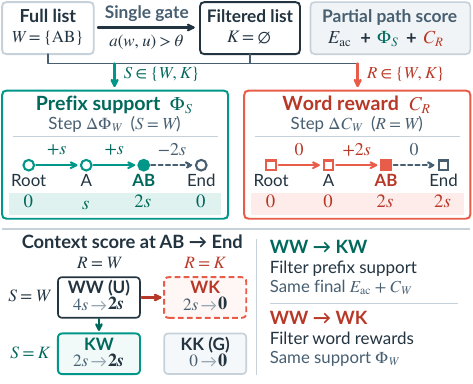}
\caption{Context scores in units of \(s\) for a single two-token hotword
AB (\(W=\{\mathrm{AB}\}\), \(K=\emptyset\)) under state-retaining
matching. Rows set prefix support \(S\) and columns set word rewards
\(R\). WW and WK retain two units of support at AB. At finalization
(End), the two scores within each column coincide.}
\end{figure}

\hypertarget{analysis-framework}{%
\section{Analysis Framework}\label{analysis-framework}}

\hypertarget{score-equivalent-supportreward-controls}{%
\subsection{Score-equivalent support--reward
controls}\label{score-equivalent-supportreward-controls}}

Prefix support acts like weight pushing: it advances score to a partial
match and returns it as the graph backs off or the utterance ends. WeNet
retains the matched state (\textbf{state-retaining matching}) because a
completed word can prefix a longer phrase, whereas Zipformer uses
\textbf{reset-on-match} and returns to the root. Let \(W\) be the
requested list for utterance \(u\) and \(K=K_\theta(W,u)\subseteq W\)
the gate-admitted subset. A partial path scores
\(E_{\mathrm{ac}}+\Phi_S+C_R\) (Figure 1), adding \textbf{prefix
support} \(\Phi_S\) from list \(S\) and \textbf{word rewards} \(C_R\)
from list \(R\) to acoustic score \(E_{\mathrm{ac}}\), where
\(\Phi_X(q)=s\,d(q)\) at depth \(d(q)\) vanishes at the root and after
utterance finalization. For native graph increment \(b_X\) from \(q\) to
\(q'\), subtracting \(\Delta\Phi_X=\Phi_X(q')-\Phi_X(q)\) leaves any
completed-word reward \(\Delta C_X=b_X-\Delta\Phi_X\). After token A
carries \(s\), completing AB adds \(3s\) in WeNet (Figure 1): \(s\)
extends support and \(2s\) rewards AB, so the path carries \(4s\) before
finalization removes the \(2s\) support.

\begin{figure*}[t]
\centering
\includegraphics[width=1\textwidth]{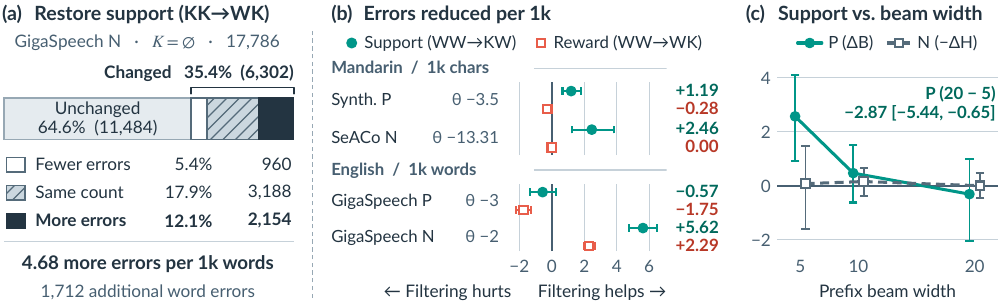}
\caption{Prefix support without rewards and the effect of filtering. (a)
GigaSpeech N with no eligible rewards (\(s=4,\theta=-2\)). Percentages
use all 17,786 requests. (b) Filtering support or rewards on Mandarin
(target-bearing synthetic P at \(s=4\), Zipformer SeACo dev N at
\(s=2.4\)) and GigaSpeech (target-bearing P, all N at \(s=4\)). Reward
filtering changed no SeACo dev N transcripts. (c) Support filtering on
standard SeACo (\(s=4,\theta=-3.5\)). Positive values in (b) and (c)
mean fewer errors. Whiskers show 95\% CIs.}
\end{figure*}

Arm \((S,R)\) adds \(\Delta(S,R)=\Delta C_R+\Delta\Phi_S\), with support
listed first. Diagonal arms \(\mathrm{WW}\) (U) and \(\mathrm{KK}\) (G)
match native full-list and gated decoding; \textbf{filtering support}
(\({\mathrm{WW}\to\mathrm{KW}}\)) restricts \(S\) at fixed rewards,
whereas \textbf{filtering rewards} (\({\mathrm{WW}\to\mathrm{WK}}\))
restricts \(R\) at fixed support. In both matching modes, support starts
and ends at zero (\(\sum\Delta\Phi_S=0\)). At fixed rewards, varying
support preserves each path's final score but can change which paths
survive beam pruning. We replayed nine fixed token sequences under both
modes, and full-split checks confirmed residual support below
\(10^{-5}\) and exact diagonal agreement with native decoding.

For deployment, \textbf{decoupled gating} sets \(S=K_{\theta_S}\) and
\(R=K_{\theta_R}\): \textbf{strict support} uses \(\theta_S>\theta_R\),
and \textbf{loose support} uses \(\theta_S<\theta_R\).

\hypertarget{acoustic-deficit-bands-forward-prediction-and-metrics}{%
\subsection{Acoustic deficit bands, forward prediction, and
metrics}\label{acoustic-deficit-bands-forward-prediction-and-metrics}}

We adapt a Viterbi confidence ratio from CTC keyword spotting
\citep{bluche2020small}. Dividing its log by the hotword's token count
puts the acoustic deficit on the same scale as the decoder's per-token
reward. Given \(T\)-frame verifier CTC log posteriors \(q_t(k)\),
\(m_t=\max_k q_t(k)\), and valid alignments \(\Pi(w,i,j)\) of
token-length-\(|w|\) word \(w\) over \([i,j]\), \textbf{Deficit-CTC}
computes \[
a(w,u)=\max_{0\le i\le j<T}\max_{\pi\in\Pi(w,i,j)}
\frac{\sum_{t=i}^{j}[q_t(\pi_t)-m_t]}{|w|}\le 0.
\] The gate admits words with \(a(w,u)>\theta\), whereas unbiased
decoding uses \(W=\emptyset\). If only the target earns a linear reward,
its best alignment has a margin of \(|w|[a(w,u)+s]\) over the framewise
best path on the same span. Raising bias from \(s_1\) to \(s_2>s_1>0\)
flips this margin from negative to positive in \(I=(-s_2,-s_1)\). A
cutoff \(\theta\ge -s_1\) excludes \(I\) and \(\theta\le -s_2\) admits
it in full without fitting the endpoints, while development data are
used to select operating points and match pass rates. Because path
merging and beam competition affect decoding, we test whether new
recoveries peak in \(I\).

Among baseline misses, \textbf{new} targets are recovered only at the
higher full-list strength and \textbf{shared} targets at both strengths,
with new recovery rates computed over all scorable baseline misses in
each bin. \textbf{Newly eligible} targets are baseline misses admitted
by lowering a cutoff, regardless of recovery. Paired
\textbf{original-list (P)} and \textbf{target-removed (N)} requests
share audio, with N replacing spoken targets by absent distractors.
GigaSpeech P includes target-free utterances in Table 2 and corpus
totals, whereas Figure 2b uses only target-bearing P requests. With
length \(L\) and edit counts \(e_0\), \(e_P\), and \(e_N\) for unbiased,
P, and N decoding, \textbf{Benefit (\(B\))} and \textbf{Harm (\(H\))}
are \[B=1000\frac{\sum(e_0-e_P)}{\sum L},\qquad
H=1000\frac{\sum(e_N-e_0)}{\sum L},
\] in edits per 1,000 characters for Mandarin or words for English
(\(10/1\text{k}=1\text{ pp}\) CER/WER). Alignments split \(\Delta B\)
into \textbf{target-span} and \textbf{background} edits, counting
insertions as target edits only between two aligned target tokens.

\hypertarget{experimental-setup}{%
\section{Experimental Setup}\label{experimental-setup}}

\textbf{CTC recognizers.} We evaluated four public recognizers without
retraining. Both WeNet systems \citep{zhang2022wenet2} used CTC prefix
search with token and prefix beams of 10 and no rescoring; sweeps varied
only the prefix beam. The English BPE WeNet Conformer reached unbiased
WERs of 6.65\% on LibriSpeech \citep{panayotov2015librispeech} and
26.65\% on GigaSpeech \citep{chen2021gigaspeech} without retuning.
Mandarin AISHELL-1 WeNet \citep{bu2017aishell} reached unbiased CERs of
10.35\% on SeACo \citep{shi2024seaco} and 8.56\% on synthetic Mandarin
\citep{hu2026qwen3tts}.

\begin{figure*}[t]
\centering
\includegraphics[width=1\textwidth]{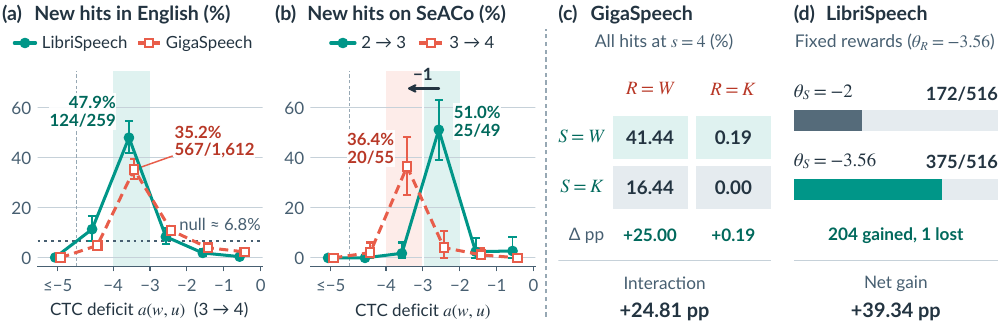}
\caption{New hits among scorable baseline misses (a,b) on LibriSpeech
(2,741/2,742), GigaSpeech (15,232), and standard SeACo (432/449).
Shading marks predicted bands, the first bin pools \(a\le-5\), whiskers
show 95\% cluster CIs and the dotted line averages permutation
references. At \(s=4\), (c) counts all hits among 1,612 GigaSpeech
misses in \((-4,-3)\) at \(\theta=-2\) (668 WW hits include 101 shared),
and (d) shows the LibriSpeech gain from extending support at fixed
rewards (95\% CI 34.91 to 43.88 pp).}
\end{figure*}

\begin{table*}[t]
\centering
\footnotesize
\setlength{\tabcolsep}{3pt}
\caption{New recoveries in the predicted band $(-s_2,-s_1)$ and adjacent one-unit bins (left = more negative). Counts cover scorable baseline misses. CIs use a paired cluster bootstrap.}
\begin{tabular*}{\linewidth}{@{\extracolsep{\fill}}lcrrrrr@{}}
\toprule
& & \multicolumn{3}{c}{New hits / baseline misses} & \multicolumn{2}{c}{Rate difference in pp [95\% CI]} \\
\cmidrule(lr){3-5}\cmidrule(l){6-7}
Dataset & $s_1\to s_2$ & Left & \textbf{Band} & Right & Band minus left & Band minus right \\
\midrule
LibriSpeech & $3\to 4$ & 21/184 & \textbf{124/259} & 29/344 & +36.46 [29.29, 44.19] & +39.45 [32.46, 46.91] \\
GigaSpeech & $3\to 4$ & 69/1,393 & \textbf{567/1,612} & 205/1,865 & +30.22 [26.37, 34.44] & +24.18 [20.21, 28.51] \\
\addlinespace[2pt]
SeACo standard & $2\to 3$ & 1/55 & \textbf{25/49} & 2/81 & +49.20 [33.67, 62.50] & +48.55 [35.31, 61.89] \\
SeACo standard & $3\to 4$ & 1/48 & \textbf{20/55} & 2/49 & +34.28 [22.42, 46.81] & +32.28 [20.99, 43.75] \\
\addlinespace[2pt]
SeACo near-homophone & $2\to 3$ & 2/55 & \textbf{24/49} & 1/81 & +45.34 [27.74, 62.82] & +47.75 [34.27, 63.83] \\
SeACo near-homophone & $3\to 4$ & 1/48 & \textbf{19/55} & 1/49 & +32.46 [18.49, 47.31] & +32.50 [19.61, 46.00] \\
\bottomrule
\end{tabular*}
\end{table*}

\textbf{Transducers.} Both transducers used beam 4. WenetSpeech
Zipformer \citep{zhang2022wenetspeech, yao2024zipformer} used blank
penalty 2 on SeACo (8.23\% unbiased CER), with WeNet or SenseVoiceSmall
INT8 \citep{an2024funaudiollm} verification at strengths 2.4 and 4.8. On
LibriSpeech, true-case FastConformer Hybrid \citep{rekesh2023fast} used
RNN-T decoding (3.01\% unbiased WER) and its CTC head for candidate
verification.

\textbf{Requests.} On LibriSpeech test-clean and test-other (73
speakers), we used published 1,000-word lists
\citep{le2021contextualized}, counting occurrences outside the common
5,000 and keeping list size fixed on N. GigaSpeech (18,768 utterances,
131 recording clusters, 12,680 target-bearing) used 1,000-word lists
excluding training-frequent targets. SeACo/AISHELL-1-NE has 1,334 dev
and 808 test utterances with 10,000-word standard and 5,000-word
near-homophone lists. We tested 20,000 synthetic Mandarin utterances
(half target-bearing) and scored VoiceCodeBench
\citep{baumgartner2026voicecodebench} with Canonical Token/Entity Match
(CTEM) using frozen English WeNet on 306-item reference-derived lists.

\textbf{Frozen protocol.} We maximized dev Benefit within each Harm
budget, breaking ties by lower Harm on \(6\times 6\) Mandarin and
\(5\times 5\) English grids. On held-out GigaSpeech, we used frozen
LibriSpeech cutoffs (\(-3\), \(-2\), \(-1.25\)) and
\textbf{pre-specified} both adjacent-bin contrasts, strength effects on
target edits, background edits, and Harm, whole-list \(2\times 2\)
controls including empty gates, and reward relaxation at fixed support.

We used frozen outputs for exploratory analyses, extending both
adjacent-bin contrasts to five other settings (Table 1). We also
examined channel-specific edit splits, selective loss, the SeACo cutoff
sweep, Figure 3c--d, and verifier overlap. For the Figure 3a null, we
permuted scores across utterances 2,000 times with recovery labels
fixed. We report pointwise 95\% CIs from 5,000 paired bootstrap draws by
speaker or recording cluster (2,000 by text cluster for synthetic
Mandarin).

\hypertarget{results}{%
\section{Results}\label{results}}

\hypertarget{prefix-support-without-word-rewards}{%
\subsection{Prefix support without word
rewards}\label{prefix-support-without-word-rewards}}

\textbf{Prefix support changed recognition even without rewards.} With
\(K=\emptyset\), support alone changed 35.4\% of 17,786 GigaSpeech N
transcripts, adding 4.68 errors per 1,000 words {[}3.97, 5.42{]} (Figure
2a). Across all GigaSpeech N requests, support filtering prevented over
twice as many errors as reward filtering. On SeACo dev N, only support
filtering helped Zipformer (2.46 fewer errors per 1,000 characters,
Figure 2b).

Filtering support curbs competing prefixes but can weaken support for
rejected targets. It reduced target errors on synthetic Mandarin. On
GigaSpeech, it reduced background errors but introduced more target
errors, leaving the net effect uncertain (Figure 2b). Filtering rewards
increased target errors in both settings. On SeACo, the gain from
filtering support diminished as the prefix beam widened, consistent with
competition for limited beam positions (Figure 2c).

\hypertarget{selective-loss-in-predicted-deficit-bands}{%
\subsection{Selective loss in predicted deficit
bands}\label{selective-loss-in-predicted-deficit-bands}}

\textbf{The peak moved with bias strength.} New recovery rates peaked in
\((-4,-3)\) for \(3\to 4\) on both English corpora, and increasing both
strengths by one shifted the SeACo peak one bin left (Figure 3a--b).
Across six settings, the predicted band outperformed both neighboring
bins (Table 1). All 12 paired 95\% CIs excluded zero. The smallest
observed gap was 24.18 percentage points over the right bin on
GigaSpeech.

On standard SeACo (\(3\to 4\)), new hits among 55 in-band misses rose
from 0 at \(-3\) to 24 at \(-4\), versus 20 with the full list.
Filtering can reduce beam competition. At \(-3\), the gate admitted
about 89\% of full-list recoveries on each English corpus. On
LibriSpeech, 77.2\% of new recoveries were rejected and remained missed,
compared with 1.6\% of shared recoveries; the corresponding rates on
GigaSpeech were 62.8\% and 2.0\%. At the same cutoff, VoiceCodeBench
showed a similar disparity among entities with identifiable gate
decisions (9/21 new vs.~4/258 shared).

On LibriSpeech, a cutoff of \(-2\) erased the target gain while leaving
the background cost, so raising bias from 3 to 4 prevented 1.16 errors
per 1,000 words with the full list but added 0.32 with the gate. On
GigaSpeech, background costs already outweighed target gains; all target
difference-in-differences (DiD) intervals lay below zero, whereas total
DiD intervals included zero at \(-3\) and \(-2\) (Table 2).

\begin{table}[t]
\centering
\footnotesize
\setlength{\tabcolsep}{1.8pt}
\caption{Increasing bias strength from 3 to 4 on GigaSpeech (per 1,000 words). $\Delta B=B(4)-B(3)$. DiD subtracts the full-list response from the gated response for each outcome.}
\begin{tabular*}{\linewidth}{@{\extracolsep{\fill}}lrrrr@{}}
\toprule
{Gate} & {$B/H$ at 3} & {$B/H$ at 4} & {$\Delta B_{\mathrm{target}}$} & {$\Delta B_{\mathrm{bg}}$} \\
\midrule
{U} & {13.59/3.18} & {12.70/7.45} & {+2.26} & {\textminus{}3.16} \\
{\textminus{}3} & {14.43/0.94} & {13.31/1.34} & {+0.56} & {\textminus{}1.68} \\
{\textminus{}2} & {11.77/0.29} & {10.02/0.42} & {+0.09} & {\textminus{}1.84} \\
{\textminus{}1.25} & {8.11/0.11} & {6.29/0.15} & {\textminus{}0.05} & {\textminus{}1.77} \\
\end{tabular*}\par
\begin{tabular*}{\linewidth}{@{\extracolsep{\fill}}lrr@{}}
\midrule
{Gate} & {Total DiD [95\% CI]} & {Target DiD [95\% CI]} \\
\midrule
{\textminus{}3} & {\textminus{}0.23 [\textminus{}0.98, +0.58]} & {\textminus{}1.70 [\textminus{}1.99, \textminus{}1.41]} \\
{\textminus{}2} & {\textminus{}0.86 [\textminus{}1.69, +0.01]} & {\textminus{}2.18 [\textminus{}2.51, \textminus{}1.86]} \\
{\textminus{}1.25} & {\textminus{}0.93 [\textminus{}1.78, \textminus{}0.03]} & {\textminus{}2.31 [\textminus{}2.65, \textminus{}1.99]} \\
\bottomrule
\end{tabular*}\par
\end{table}

\hypertarget{reward-eligibility-alone-leaves-a-recovery-gap}{%
\subsection{Reward eligibility alone leaves a recovery
gap}\label{reward-eligibility-alone-leaves-a-recovery-gap}}

\textbf{The effect of prefix support depended on which words could earn
rewards.} In \((-4,-3)\) on GigaSpeech (\(s=4,\theta=-2\)), restoring
support raised target hit rates by 25.00 percentage points with full
rewards versus 0.19 with filtered rewards (Figure 3c), an interaction of
\(+24.81\) points {[}21.85, 27.82{]}.

On GigaSpeech, we fixed the support cutoff at \(-2\) and lowered the
reward cutoff from \(-2\) to \(-3.56\), the threshold selected on
LibriSpeech dev. Of 350 newly eligible in-band targets recovered only at
the higher full-list strength, 214 remained missed under both relaxed
and full rewards.

On LibriSpeech, lowering the reward cutoff from \(-2\) to \(-3.56\) made
516 baseline misses newly eligible, of which 172 were recovered.
Extending support to the same threshold raised this count to 375 (Figure
3d). At fixed rewards, the decoder gained 203 net hits among these 516
targets, compared with just one among the other 2,226 baseline misses
(three gained, two lost). Across the test set, extending support
prevented 2.19 errors per 1,000 words on positive requests and added
0.39 on negative requests.

\hypertarget{threshold-adjustment-and-verifier-ranking}{%
\subsection{Threshold adjustment and verifier
ranking}\label{threshold-adjustment-and-verifier-ranking}}

\textbf{At dev \(H\le5\), coupled gating raised test Benefit and lowered
Harm relative to U on both corpora} (Table 3A). No tested decoupled
policy dominated its budget-matched coupled baseline. A tighter support
cutoff can weaken support for newly eligible targets, while a looser one
adds competing prefixes on negative requests. At this budget on
LibriSpeech, loose support reduced Harm by 39\% at a cost of 0.33
Benefit per 1,000 words.

Deficit-CTC predicts the recovery band without calibration. On
LibriSpeech, its Benefit was similar to that of VISH-style CTC
\citep{gu2026vish} at matched dev pass rates. Paired CIs for the
difference spanned zero under both budgets. Tight gates reversed the
gains from stronger biasing for both methods.

We next changed the verifier itself to test the role of ranking at a
fixed dev pass rate. At the tighter SeACo setting, each verifier
admitted 1,672 candidates on dev, including 401 the other excluded. With
Zipformer fixed, replacing WeNet with SenseVoiceSmall INT8 prevented
7.06 additional errors per 1,000 characters on test (Table 3B), while
the Harm point estimate was slightly lower. The gain persisted at
\(s=2.4\) (+4.73 per 1,000 characters), whereas the looser gate showed
no clear gain at 4.8.

\begin{table}[t]
\centering
\footnotesize
\setlength{\tabcolsep}{1.8pt}
\caption{A reports test $B/H$ per 1k. Across standard and near-homophone lists, SeACo uses mean $B$ and maximum $H$. Full-list U gives 14.24/9.39 on SeACo (chars) and 15.09/2.22 on LibriSpeech (words). Budgets apply on dev only. $\dagger\,$Unbiased (0/0); no strict-support pair on the frozen grid met this dev budget. B reports paired differences (SenseVoiceSmall INT8 minus WeNet) at matched dev pass rates on standard SeACo (/1k chars).}
\begin{tabular*}{\linewidth}{@{\extracolsep{\fill}}lrrr@{}}
\toprule
\multicolumn{4}{@{}l}{\textbf{A \quad WeNet thresholds}\quad Test $B/H$ at $s=4$} \\[1.5pt]
{Set, dev $H$} & {Coupled} & {Strict supp.} & {Loose supp.} \\
\midrule
{SeACo $\le 1$} & {7.14/0.70} & {unbiased$^\dagger$} & {7.68/0.78} \\
{SeACo $\le 5$} & {15.02/6.44} & {14.78/5.82} & {15.13/6.52} \\
{LibriSpeech $\le 1$} & {13.80/0.71} & {12.63/0.69} & {13.79/0.73} \\
{LibriSpeech $\le 5$} & {15.29/1.96} & {14.80/1.40} & {14.95/1.19} \\
\end{tabular*}\par
\begin{tabular*}{\linewidth}{@{\extracolsep{\fill}}lrr@{}}
\midrule
\multicolumn{3}{@{}l}{\textbf{B \quad Zipformer verifier swap}\quad SeACo, fixed $s=4.8$} \\[1.5pt]
{Dev cut} & {$\Delta B$ [95\% CI]} & {$\Delta H$ [95\% CI]} \\
\midrule
{Tight} & {\textbf{+7.06} [+4.65, +9.95]} & {\textminus{}0.16 [\textminus{}1.25, +0.97]} \\
{Loose} & {\textminus{}1.09 [\textminus{}3.04, +0.69]} & {+0.23 [\textminus{}2.24, +2.79]} \\
\bottomrule
\end{tabular*}\par
\end{table}

\hypertarget{discussion-and-operational-implications}{%
\section{Discussion and Operational
Implications}\label{discussion-and-operational-implications}}

\textbf{Choosing an intervention.} For a bias increase from 3 to 4, a
cutoff of \(-3\) excludes \((-4,-3)\), \(-3.5\) admits its upper half in
score space, and \(-4\) admits the entire band. If a coupled cutoff
blocks the predicted band, first test a lower cutoff; if newly eligible
targets still fail, vary support at fixed rewards. This intervention
measures the net effect of changing the support list---including shared
prefixes, competing paths, and support retained after a word
completes---without pinpointing individual pruning events. Under a tight
Harm budget, compare verifiers at matched development pass rates on both
Benefit and Harm.

\textbf{Scope of the prediction.} The predicted endpoints assume
same-model CTC scores and linear per-token rewards. On FastConformer
Hybrid (\(1\to 3\), \(n=1{,}385\) baseline misses), new recovery rates
peaked at 27.0\% in the predicted band \((-3,-1)\), versus 20.0\% in
\((-5,-3]\). New recoveries were more likely than shared ones to be
rejected by a tight gate and remain missed. Aligning auxiliary CTC
scores with transducer rewards could sharpen this prediction. For
speech-LLM prefilters \citep{gu2026vish, guo2026coala} and gated logit
biasing \citep{wu2026afg}, we propose testing whether admitting an
entity under a fixed prompt budget raises its first-token probability
and leads to a correct full mention.

\hypertarget{conclusion}{%
\section{Conclusion}\label{conclusion}}

A hotword can influence recognition without ever earning a reward, and
earning eligibility for a reward does not ensure that the decoder can
exploit it. With same-model CTC scores, linear reward changes predict
without calibration the acoustic deficit band where new recoveries peak,
showing why coupled cutoffs selectively remove them and why restoring
prefix support closes the resulting recovery gap among newly eligible
targets. When tight Harm budgets prevent lowering the cutoff, the
acoustic verifier's candidate ranking governs which hotwords receive
both prefix support and word rewards. We therefore recommend evaluating
admission cutoffs, verifier rankings, and search support as separate
design choices rather than judging a filter by overall error rates
alone.

\clearpage
\hypertarget{generative-ai-use-disclosure}{%
\section{Generative AI Use Disclosure}\label{generative-ai-use-disclosure}}

We did not use generative AI tools for producing a significant part of
this manuscript. Generative AI tools have been used for editing and
polishing the manuscript. All research questions, experimental
protocols, frozen operating points, raw decoding runs, statistical
definitions, and scientific claims were directed, audited against raw
artifacts, and verified by the authors, who take full responsibility for
all content. The automated CTEM judge used for VoiceCodeBench scoring is
part of the benchmark evaluation methodology.

\bibliographystyle{IEEEtran}
\bibliography{references}
\end{document}